\documentclass[aps,prl,reprint,superscriptaddress,longbibliography]{revtex4-2}

\usepackage{amsmath,amssymb,bm}
\usepackage{graphicx}
\usepackage[colorlinks=true,allcolors=blue]{hyperref}

\AtBeginDocument{\let\origcite\cite \renewcommand{\cite}[1]{\mbox{\origcite{#1}}}}
\begin{document}

\title{Hindered Translation Dominates Entropy Changes in Laser-Induced Temperature-Jump Measurements at Pt(111) Electrodes}

\author{Antonia Gerstenberg}
\affiliation{Fritz-Haber-Institut der Max-Planck-Gesellschaft, Berlin, Germany}
\author{Nicolas Bergmann}
\affiliation{Fritz-Haber-Institut der Max-Planck-Gesellschaft, Berlin, Germany}
\author{Karsten Reuter}
\affiliation{Fritz-Haber-Institut der Max-Planck-Gesellschaft, Berlin, Germany}
\author{Nicolas G.~H\"ormann}
\email{hoermann@fhi.mpg.de}
\affiliation{Fritz-Haber-Institut der Max-Planck-Gesellschaft, Berlin, Germany}
\begin{abstract}

This work investigates entropy changes of an electrified Pt(111)/water interface via bias- and temperature-dependent molecular dynamics simulations using the machine-learned potential \mbox{RAZOR}. The entropy is assessed via a direct temperature-derivative and a fluctuation-based route. Both methods independently place the entropy maximum at negative charge, in good agreement with experimental findings. Contrary to prevailing views which consider dipolar disorder, we identify hindered translational motion towards more positive biases as the cause behind maximum entropies at negative charge.
\end{abstract}

\maketitle

Water structure at the metal/water interface is jointly shaped by chemical interactions, electrode charge and temperature~\cite{garciaaraez_2009_potential,briegamartos_2021_cation} -- and in turn influences electrocatalytic activity, for instance through the energy required to reorganize interfacial water during charge transfer across the double layer~\cite{Ledezma-Yanez_2017_Interfacial}. 
A thermodynamic measure of this water structure is the double-layer entropy, which is maximal at the \emph{charge} (or \emph{potential}) \emph{of maximum entropy}, CME (PME)~\cite{Climent2002,garciaaraez_2009_potential}. At the CME, interfacial water is most disordered and thus most easily reorganized, which has been linked to enhanced electrocatalytic activity~\cite{petersen_2025_determining,Haid2022}.

Experimentally, the entropy of double-layer formation can be probed via laser-induced temperature-jump measurements, in which nanosecond laser pulses briefly heat the interface under coulostatic (open-circuit, constant-charge) conditions and the resulting transient shift in electrode potential is recorded~\cite{Climent2002,garciaaraez_2009_potential}. This shift yields the temperature coefficient of the electrode potential $\phi$ at fixed surface charge density $\sigma$, $(\partial\phi/\partial T)_\sigma$, which is related to the charge dependence of the interfacial entropy $S$ by the Maxwell relation~\cite{Climent2002,garciaaraez_2009_potential}
\begin{equation}
\left(\frac{\partial\phi}{\partial T}\right)_{\sigma}=-\left(\frac{\partial S}{\partial\sigma}\right)_{T} \quad .
\label{eq:maxwell}
\end{equation}
On a molecular level, correspondingly measured CMEs are commonly interpreted in terms of dipole orientation. The interfacial field aligns water dipoles, and the entropy peaks where their net orientation is minimized~\cite{Climent2002,garciaaraez_2009_potential,Zhang2026Entropy}. 

Intriguingly, this established view is challenged for one of the most widely used model electrodes, Pt(111). Here, even the sign of the CME remains unresolved. Temperature-jump experiments place it near $-4~\mu\mathrm{C\,cm^{-2}}$, but cannot distinguish it from zero charge within their uncertainty~\cite{garciaaraez_2009_potential,Garcia-Araez_2009_Separation}. Beyond its position, the molecular origin of the CME has not been tested directly. In this work, we address this via direct atomistic modeling using the RAZOR machine-learned interatomic potential (MLIP)~\cite{bergmann_2025_mlip,bergmann_2026_dielectric} to resolve the interfacial entropy of Pt(111)/water across charge and temperature. The RAZOR MLIP is designed to learn energies and forces at electrified interfaces as e.g., described by density-functional theory codes coupled to an implicit solvent environment. As a charge-aware MLIP, it additionally provides direct access to the electrode potential $\phi$.

\begin{figure}[t]
\includegraphics[width=0.48\textwidth]{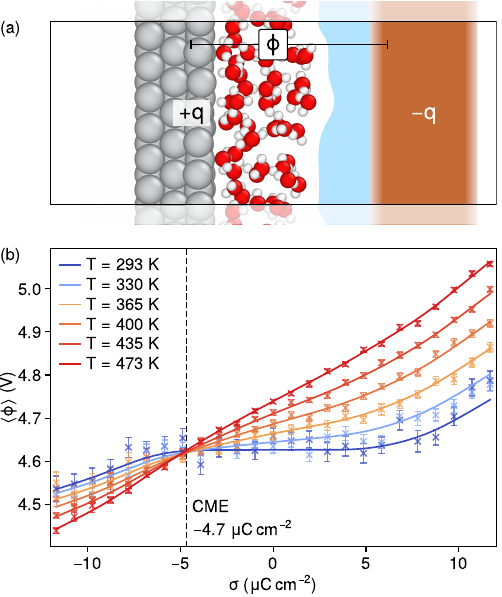}
\caption{Simulation setup and direct-derivative route to the CME.
(a) $(4\times6)$ Pt(111) slab with 48 explicit water molecules ($\lesssim10$~\AA). The RAZOR model was trained on PBE-D3 data computed with the solvated jellium model (SJM), in which the entire counter charge (orange) is placed as a uniform jellium region within the implicit solvent (blue).
(b) Mean potential $\langle\phi\rangle$ versus surface charge density $\sigma$ at six temperatures. Markers show means over 50 independent MD runs per charge (error bars: standard error of the mean), and lines a joint fit of $\langle\phi\rangle(\sigma,T)$ across all temperatures, constrained to positive differential capacitance (Sec.~S3\,A in the SM). Arrows indicate the sign of $(\partial\phi/\partial T)_\sigma$, the dashed line marks the CME, where the isotherms intersect.}
\label{fig1}
\end{figure}

Mirroring the coulostatic conditions of the temperature-jump experiments, we perform molecular dynamics (MD) simulations in the canonical (NVT) ensemble at fixed electrode charge of the Pt(111)/water interface with 48 water molecules, using the RAZOR MLIP of Ref.~\cite{bergmann_2026_dielectric}, trained on PBE-D3 data~\cite{PBE, Grimme_2010_D3, Grimme_2011_BJ}. The setup is illustrated in Fig.~\ref{fig1}(a). The simulations cover charges up to $\pm11.7~\mu\mathrm{C\,cm^{-2}}$ ($\pm1.2~e$ per $(4\times6)$ surface cell) at six temperatures between 293 and 473~K, and track the potential $\phi$ along each trajectory (see Sec.~S1 of the Supplemental Material (SM)~\cite{SM} and Refs.~\cite{ase,packmol,langevin,Eilers_1996_Flexible,WebPlotDigitizer,2020SciPy-NMeth,Eggert_2026_Disentangling} therein). With the solvated jellium model (SJM)~\cite{SJM} used as counter-charging scheme during training, no explicit ions are required for biasing the interface and the Pt(111) surface remains free of adsorbates. Consequently, the average potential $\langle\phi\rangle$ of our simulations at zero bias charge equals the \emph{potential of zero free charge} (PZFC), the reference against which experiments locate the CME~\cite{garciaaraez_2009_potential,feliu_2024_pt}. 

In our fixed-charge simulations, the mean potential $\langle\phi\rangle$ equals the derivative of the free energy with respect to charge, so that Eq.~\eqref{eq:maxwell} applies directly (derivation in Sec.~S2). We evaluate $(\partial\phi/\partial T)_\sigma$ in Eq.~\eqref{eq:maxwell} in two independent ways. The first follows the temperature-jump experiment: it tracks how the mean potential $\langle\phi\rangle$ changes with temperature at fixed charge and we refer to it as the direct-derivative route. Even at the extended time scales accessible by MLIP-MD, the isotherms of $\langle\phi\rangle$ remain noisy, particularly at low temperature, where the interfacial water dynamics is slow (and particularly pronounced for the PBE functional~\cite{Gillan_2016_Perspective}). This noise prevents accurate finite differences between neighboring temperatures. We therefore fit a smooth function to $\langle\phi\rangle(\sigma,T)$, constrained to a positive differential capacitance $(\partial\phi/\partial\sigma)_T \geq 0$, which allows us to evaluate $(\partial\phi/\partial T)_\sigma$ by differentiating the fit with respect to $T$ (Sec.~S3\,A in the SM).

Figure~\ref{fig1}(b) illustrates the CME as the point where the fitted isotherms intersect at $\sigma_\mathrm{CME} \approx -4.7~\mu\mathrm{C\,cm^{-2}}$. At the zero crossing $(\partial\phi/\partial T)_\sigma$ changes sign, being negative below the CME and positive above it. The fact that all fitted isotherms roughly cross at one unique charge, points towards a negligibly small temperature dependence of the CME.

The second route relies on a general property of the canonical ensemble, namely that the temperature derivative of any mean observable is given by its covariance with the energy. Applied to the electrode potential at fixed charge, this gives
\begin{equation}
\left(\frac{\partial \phi}{\partial T}\right)_{\sigma}
=\frac{1}{k_{\mathrm B}T^{2}}\,\mathrm{Cov}_{T,\sigma}(\phi,E) \quad ,
\label{eq:cov}
\end{equation}
where $\phi$ and $E$ on the right-hand side denote the instantaneous electrode potential and potential energy (derivation in Sec.~S4\,A in the SM). The thermal coefficient $(\partial\phi/\partial T)_\sigma$, and with it the CME, then follows directly from the equilibrium fluctuations of $\phi$ and $E$ at a single temperature. No simulations at neighboring temperatures are needed, which reduces the computational cost and errors from finite temperature steps.

\begin{figure*}[t]
\includegraphics[width=\textwidth]{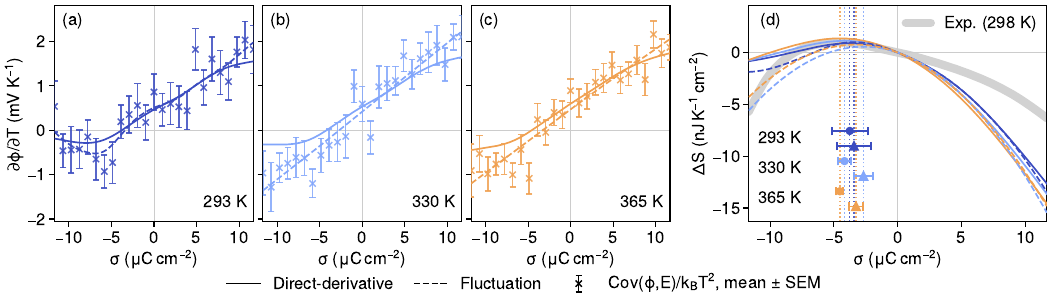}
\caption{Comparison of the direct-derivative and fluctuation routes to the CME.
(a)--(c) $(\partial\phi/\partial T)_\sigma$ at 293, 330, and 365~K (remaining temperatures in Sec.~S4\,C in the SM). Crosses show the fluctuation estimate $\mathrm{Cov}_{T,\sigma}(\phi,E)/k_\mathrm{B}T^2$ from simulations at each single temperature, averaged over 50 independent runs (error bars: standard error of the mean, SEM), dashed lines a weighted smoothing spline through them (Sec.~S4\,B in the SM), and solid lines the temperature derivative of the joint fit in Fig.~\ref{fig1}(b).
(d) Entropy $\Delta S(\sigma)$ obtained by integrating $(\partial\phi/\partial T)_\sigma$ from $\sigma=0$ (solid: direct-derivative, dashed: fluctuation), compared with the water contribution to the formation entropy at 298~K from temperature-jump experiments~\cite{Garcia-Araez_2009_Separation} (gray, Sec.~S6 in the SM). Circles (direct-derivative) and triangles (fluctuation) mark the entropy maxima, with horizontal bars giving their bootstrap uncertainty (standard deviation), dotted lines indicate their positions.}
\label{fig2}
\end{figure*}
  
Figure~\ref{fig2} compares the fluctuation estimate of the thermal coefficient, evaluated independently at each temperature, with the direct derivative of the fit in Fig.~\ref{fig1}(b). To remain close to ambient conditions, Fig.~\ref{fig2} is restricted to the three lowest temperatures (293--365~K, remaining temperatures in Sec.~S4\,C in the SM), which tentatively covers the temperature uncertainty due to laser-induced heating in the experiments~\cite{climent_2006_potential,garciaaraez_2009_potential} and DFT functional errors~\cite{Gillan_2016_Perspective}. Across all simulated temperatures (293--473~K), the fluctuation route reproduces the zero crossing and places the CME between $-5.2$ and $-2.7~\mu\mathrm{C\,cm^{-2}}$. This agrees in sign and magnitude with the direct-derivative values ($-5.4$ to $-3.8~\mu\mathrm{C\,cm^{-2}}$, Table~S1 in the SM). Our simulations not only provide direct access to the characteristic zero crossings of the temperature coefficient, but equally to the relative entropy change $\Delta S(\sigma)$ with bias charge by integration along $\sigma$. The results are plotted in Fig.~\ref{fig2}(d) together with experimental values from Ref.~\cite{Garcia-Araez_2009_Separation}. Overall, we find excellent quantitative agreement for $\Delta S$ in the vicinity of the CME, where $\Delta S(\sigma)$ has a maximum. For biases beyond the CME $\pm5~\mu\mathrm{C\,cm^{-2}}$ the deviations from the experimental values start to increase, likely due to effects of H and OH adsorption present in the experiments, but absent in the present theoretical study~\cite{Garcia-Araez_2009_Separation}.

Both routes thus place the CME close to the experimental estimate at $\sim-4~\mu\mathrm{C\,cm^{-2}}$~\cite{Garcia-Araez_2009_Separation}. Whereas experiment could not distinguish this value from zero within the uncertainty, our simulations clearly support its negative sign, at least at the here employed PBE-D3 level of theory. This places Pt(111) alongside gold and mercury~\cite{Climent2002,climent_2006_potential, Zhang2026Entropy}. 

Within statistical uncertainty neither route resolves a temperature dependence of the CME. In contrast, the PZFC rises on average by $\sim0.6$~mV\,K$^{-1}$ between 293 and 473~K, from $\sim4.63$~V ($\sim0.19$~V vs.\ the standard hydrogen electrode, SHE) at room temperature (Table~S1 in the SM). The latter value is $0.1$~V below experimental estimates of the potential of zero (free) charge~\cite{feliu_2024_pt,Xu_2023_Optical,Ojha_2020_Double} and in good agreement with PBE-based {\em ab initio} MD results from the literature~\cite{Le_2017_Determining}. Since the CME lies at negative surface charge and $\phi$ increases monotonically with $\sigma$, the PME lies below the PZFC at all temperatures above room temperature. The gap widens from $20\pm6$~mV at 330~K to $135\pm11$~mV at 473~K, mainly because the PZFC rises with temperature, while the PME decreases by only $\sim20$~mV. At 293~K, the two nearly coincide due to the large differential capacitance, preventing any meaningful prediction for these conditions.

Having established the negative CME position, we now turn to the central question of its molecular origin.
On mercury and gold, the negative CME has been attributed to the chemical water--metal interaction that orients interfacial water with its oxygen toward the surface at zero charge, so that a small negative charge is needed to maximize dipole disorder~\cite{climent_2006_potential,garciaaraez_2009_potential}. The same behavior is expected for platinum~\cite{climent_2006_potential,briegamartos_2021_cation,petersen_2025_determining}. Testing whether dipole orientation sets the CME requires both a realistic metal--water interaction and the thermodynamic CME. Previous computational studies met only one of these requirements: classical force-field simulations obtained the thermodynamic CME but lack the chemisorption of water on the metal~\cite{Sundararaman2023}, whereas {\em ab initio} simulations located the PME from work function statistics rather than from its thermodynamic definition~\cite{petersen_2025_determining}. 

\begin{figure*}[t]
\includegraphics[width=\textwidth]{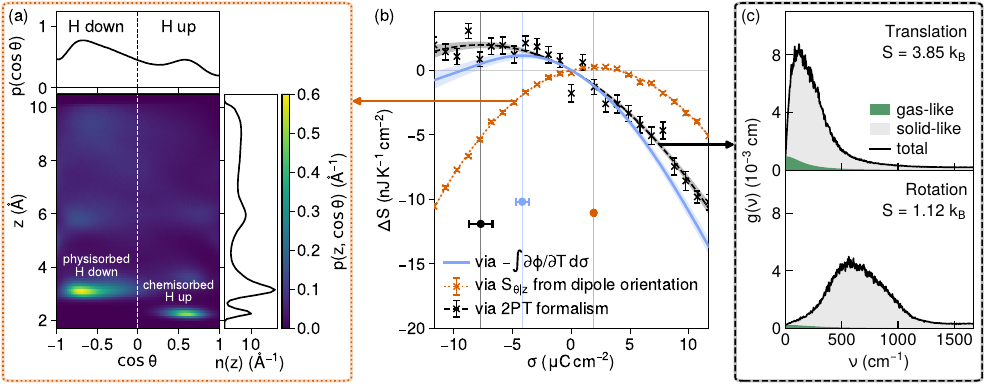}
\caption{Molecular origin of the CME: dipole orientation versus molecular motion. All panels at 330~K.
(a) Example of the $S_{\theta|z}$ input at $\sigma=-2.9~\mu\mathrm{C\,cm^{-2}}$ (see Sec.~S7\,A of the SM): joint distribution $p(z,\cos\theta)$ of the water center-of-mass height $z$ and the angle $\theta$ between dipole and surface normal, with marginals $n(z)$ and $p(\cos\theta)$. The dashed line ($\cos\theta=0$) separates H-down from H-up orientations. The probability distribution visualizes how chemisorbed H-up orientations are counterbalanced by physisorbed H-down in the interfacial bilayer. 
(b) Interfacial entropy $\Delta S(\sigma)$ relative to $\sigma=0$ from the direct-derivative route [light blue, solid, as in Fig.~\ref{fig2}(d)], from $S_{\theta|z}$ (orange, dotted), and from the two-phase thermodynamic (2PT) model (black, dashed), for which we only consider the translational and rotational contributions (see text and Sec. S9 B of the SM). Crosses show values with standard errors, lines weighted cubic fits, bands their standard deviations, and circles the maxima.
(c) Examples of the input to the 2PT model at $\sigma=-2.9~\mu\mathrm{C\,cm^{-2}}$: the translational and rotational densities of states $g(\nu)$, split into a gas-like and a solid-like parts. Reported values for $S$ denote the entropy per molecule. 
}
\label{fig3}
\end{figure*}  

Our simulations meet both requirements and allow a direct test. We quantify the disorder of the water dipoles by the dipole-orientation entropy $S_{\theta|z}$, the Shannon entropy of $\cos\theta$, where $\theta$ is the angle between the water dipole, and the surface normal, resolved in height and summed over all water molecules [Fig.~\ref{fig3}(a) and Sec.~S7\,A in the SM].
Surprisingly, at all temperatures, $S_{\theta|z}$ peaks at positive charge and thus on the opposite side of zero from the theoretically determined CME [see Fig.~\ref{fig3}(b) and Sec.~S7\,C in the SM for the other temperatures]. This thus contradicts the explanation of a negative CME from the dipolar bias by chemisorption. Indeed, chemisorbed water in the first layer ($z<2.6$~\AA) binds through its oxygen and keeps its hydrogens pointing away from the surface at all simulated charges [Fig.~\ref{fig3}(a)]. However, the overall dipole orientation follows another trend, as the H-down water of the adjacent layers counterbalances the chemisorbed H-up water, leaving the interfacial water with a net H-down dipole at PZFC conditions. The total dipole is canceled only at positive charge, near $+2~\mu\mathrm{C\,cm^{-2}}$, which is then where the dipole disorder peaks (see Sec.~S7\,B in the SM for a layer-resolved analysis).

To test whether this result depends on how the orientation is described, we also computed the dipole-orientation entropy pooled over all heights and the joint entropy of the dipole tilt and the rotation of the molecular plane about it, resolved with height. In both cases, the maximum remains at positive charge. Including the orientational correlation between neighboring molecules~\cite{LazaridisKarplus1996} changes the entropy by a similar amount as the one-body term, which flattens the entropy curves and moves the maximum, but does not recover the CME (see Sec.~S8 in the SM). The orientation of individual water molecules alone therefore does not account for the CME.

These analyses therefore show that an assignment and interpretation of entropy changes purely from molecular orientations is incomplete. Instead, higher-order correlations and molecular motion have to be considered. We support this statement through an analysis via the two-phase thermodynamic (2PT) model~\cite{LinBlancoGoddard2003,Lin_2010_TwoPT,PascalLinGoddard2011,Dominguez_2pt}. This model estimates the entropy from the densities of states of translation, rotation and intramolecular vibration, obtained from the Fourier transform of the corresponding velocity autocorrelation functions. It estimates the contribution of each motion separately and adds them up to obtain the total entropy. For translation and rotation, it is split into a diffusive, gas-like part and a solid-like part. The gas-like part is treated as a hard-sphere gas for translation and as rigid rotors for rotation, and the solid-like part as harmonic oscillators. Intramolecular vibrations have no diffusive part and are treated entirely via harmonic oscillator statistics. Since our trajectories are recorded every 10~fs, they do not resolve intramolecular vibrations, and we include only translation and rotation in the entropy [Fig.~\ref{fig3}(c)]. An analysis justifying this choice is given in Sec.~S9\,B of the SM. Although the 2PT method is approximate~\cite{Sun_2017_TwoPhase,Madarasz_2021_TwoFaces}, its systematic errors largely cancel in entropy differences~\cite{Conti_2023_Electric}, and we use it here only as a tool to rationalize the observed charge dependence.

Indeed, within the 2PT model, we find that the entropy peaks at $\sigma\approx-7.7~\mu\mathrm{C\,cm^{-2}}$ and thus close to the CME value we obtained from the simulations. Around zero charge, the slope of the entropy also agrees with the one obtained from Eq.~\eqref{eq:maxwell}. Unlike the dipole-orientation entropy, the 2PT entropy thus captures the negative sign of the CME [Fig.~\ref{fig3}(b)]. This suggests that this sign is set by how charge hinders molecular motion rather than by how it orients individual molecules.

As in bulk water~\cite{Conti_2023_Electric} and at uncharged metal–water interfaces~\cite{Dominguez_2pt}, translation carries most of the 2PT entropy of the interfacial water [Fig.~\ref{fig3}(c)]. It also dominates the charge dependence. Over the simulated charge range at 330~K, the translational entropy changes by $\sim9$~nJ\,K$^{-1}$\,cm$^{-2}$, compared with $\sim2$~nJ\,K$^{-1}$\,cm$^{-2}$ for rotation. Rotation decreases again at negative charge, so that the total entropy flattens into a plateau there. Resolved by layer (Sec.~S9\,D in the SM), the higher entropy at negative charge arises from fewer molecules in the strongly bound first layer and from faster in-plane diffusion in the second layer. The same behavior is found at all other temperatures (Sec.~S9\,C in the SM). At positive charge, the reduced translational entropy is accompanied by more closed hydrogen-bonded rings in the interfacial water (Sec.~S10 in the SM). The rings indicate a more strongly connected hydrogen-bond network, consistent with the restricted translation.

In summary, use of the charge-aware RAZOR MLIP allowed to resolve the charge and temperature dependence of the interfacial entropy of Pt(111)/water. We locate the CME by directly differentiating the mean potential with respect to temperature and by an equilibrium fluctuation route introduced here. Both routes are consistent with experiment and support the negative sign of the CME for Pt(111). The prevailing explanation for this sign in terms of field-induced orientation of water dipoles is not supported. Instead, we show that the dipole-orientation entropy peaks at positive charge for all tested descriptors. Only the 2PT entropy recovers the maximum at negative charge. The sign of the CME is therefore rather set by translation, whose reduction at positive charge is accompanied by more closed hydrogen-bonded rings. Conceptually, the CME thus reflects how charge restricts molecular motion within the hydrogen-bond network rather than how it orients individual molecules. Requiring simulations only at a single temperature, the low computational cost of the fluctuation route makes the CME readily accessible for other electrodes and electrolytes.

\vspace{2mm}
\textit{Acknowledgments}---We acknowledge the German Research Foundation for funding via the DFG Cluster of Excellence e-conversion EXC 2089/1 and the Max Planck Computing and Data Facility (MPCDF) for providing computational resources.

\vspace{2mm}
\textit{Data availability}---Data will be made publicly available upon publication. Until then, they are available upon reasonable request from the authors.

\bibliography{references}

\end{document}